\documentclass[pdflatex,sn-mathphys-num,oneside]{sn-jnl}

\makeatletter
\@twosidefalse
\@mparswitchfalse

\makeatother

\usepackage{graphicx}%
\usepackage{multirow}%
\usepackage{amsmath,amssymb,amsfonts}%
\usepackage{amsthm}%
\usepackage{mathrsfs}%
\usepackage[title]{appendix}%
\usepackage[dvipsnames]{xcolor}%
\usepackage{textcomp}%
\usepackage{manyfoot}%
\usepackage{booktabs}%
\usepackage{algorithm}%
\usepackage{algorithmicx}%
\usepackage{algpseudocode}%
\usepackage{listings}%
\usepackage{siunitx}
\usepackage{braket}
\usepackage{makecell}
\usepackage[all]{hypcap}

\newcommand{\ee}{\text{e}}
\newcommand{\ii}{\text{i}}

\usepackage{hyperref}
\renewcommand{\orcid}[1]{\href{https://orcid.org/#1}{\includegraphics[width=7pt]{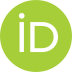}}}

\DeclareSIUnit{\gauss}{G}

\hypersetup{
    pdftitle={Double-diffraction interferometry with hybrid Bragg and Raman atom optics},
    pdfauthor={Simon Kanthak and Ekim T. Han{\i}meli and Mikhail Cheredinov and Matthias Gersemann and Sven Herrmann and Markus Krutzik and Ernst M. Rasel and Enno Giese and Sven Abend},
    pdfsubject={Research article},
    pdfkeywords={quantum sensing; matter-wave-interferometry; Bose-Einstein condensates; atom optics}
}

\usepackage{etoolbox}

\makeatletter

\patchcmd{\@maketitle}
  {Corresponding author(s). E-mail(s):}
  {{\small Corresponding author(s). E-mail(s):}}
  {}{}

\patchcmd{\equalcont}
  {$^{\dagger}$}
  {$^{\scriptscriptstyle\dagger}$}
  {}{}

\patchcmd{\@maketitle}
  {\removelastskip\vskip24pt}
  {\removelastskip\vskip12pt}
  {}{\typeout{WARNING: spacing patch failed}}

\patchcmd{\@maketitle}
  {\vskip 24pt}
  {\vskip 24pt}
  {}{}

\makeatother

\unnumbered

\begin{document}
\title[Double-diffraction interferometry with hybrid Bragg and Raman atom optics]{\Large \centering Double-diffraction interferometry\\ with hybrid Bragg and Raman atom optics}

\affil[1]{\small \orgdiv{Institut f\"ur Physik}, \orgname{Humboldt-Universit\"at zu Berlin}, \orgaddress{\street{Newtonstr. 15}, \city{Berlin}, \postcode{D-12489}, \country{Germany}}}

\affil[2]{\small \orgdiv{Zentrum f\"ur angewandte Raumfahrttechnologie und Mikrogravitation (ZARM)}, \orgname{Universit\"at Bremen}, \orgaddress{\street{Am Fallturm 2}, \city{Bremen}, \postcode{D-28359}, \country{Germany}}}

\affil[3]{\small\orgdiv{Institut f\"ur Quantenoptik}, \orgname{Leibniz Universit\"at Hannover}, \orgaddress{\street{Welfengarten 1}, \city{Hannover}, \postcode{D-30167}, \country{Germany}}}

\affil[4]{\small\orgdiv{Ferdinand-Braun-Institut (FBH)}, \orgaddress{\street{Gustav-Kirchhoff-Str. 4}, \city{Berlin}, \postcode{D-12489}, \country{Germany}}}

\affil[5]{\small\orgname{Technische Universit{\"a}t Darmstadt}, \orgdiv{Fachbereich Physik, Institut f{\"u}r Angewandte Physik} , \orgaddress{\street{Schlo{\ss}gartenstr. 7}, \city{Darmstadt}, \postcode{D-64289}, \country{Germany}}}

\author[1]{\normalsize \fnm{Simon} \sur{Kanthak}\,\orcid{0000-0002-6576-8753}}
\equalcont{\small These authors contributed equally to this work.}

\author[2]{\normalsize \fnm{Ekim T.} \sur{Han{\i}meli}\,\orcid{0000-0003-1221-7760}}
\equalcont{\small These authors contributed equally to this work.}

\author[3]{\normalsize \fnm{Mikhail} \sur{Cheredinov}\,\orcid{0009-0008-4808-5302}}

\author[3]{\normalsize \fnm{Matthias} \sur{Gersemann}\,\orcid{0000-0003-1171-0166}}

\author[2]{\normalsize \fnm{Sven} \sur{Herrmann}\,\orcid{0000-0001-8195-580X}}

\author[1,4]{\normalsize \fnm{Markus} \sur{Krutzik}\,\orcid{0000-0001-9591-9252}}

\author[3]{\normalsize \fnm{Ernst M.} \sur{Rasel}\,\orcid{0000-0001-7861-8829}}

\author[5]{\normalsize \fnm{Enno} \sur{Giese}\,\orcid{0000-0002-1126-6352}}

\author*[3]{\normalsize \fnm{Sven} \sur{Abend}\,\orcid{0000-0001-9539-3780}}\email{\small abend@iqo.uni-hannover.de}

\abstract{Space-borne atom interferometry promises unprecedented opportunities for precision geodesy and tests of fundamental physics, benefiting from the extended free-fall times enabled by microgravity. In this environment, double diffraction naturally leads to symmetric atom interferometers with enhanced phase sensitivity and noise suppression, but is susceptible to parasitic interferometer paths that degrade the interferometric signal. 
This scheme can be driven by Bragg transitions, which preserve the internal state and thus avoid state-dependent systematic effects, or by Raman transitions, which change it and thereby allow unwanted atoms to be removed with resonant light.
Here, we introduce a hybrid atom-optics approach combining Bragg and Raman double diffraction with delta-kick collimated Bose-Einstein condensates to selectively manipulate both internal and external atomic degrees of freedom. Our method enables the suppression of multipath interference, thereby improving interferometric precision and accuracy through reduced technical phase noise and systematic phase shifts at the tens-of-milliradian level.}


\maketitle

\section{Introduction}\label{sec:1}

Atom interferometers are among the most sensitive devices for measuring inertial forces, atomic properties, and fundamental constants, and are foreseen in many applications ranging from geodesy and navigation to fundamental physics research~\cite{geiger20,herrmann10}.
Pushing measurement sensitivity further requires longer interrogation times and reduced environmental disturbances, making space-based implementations particularly promising.
Accordingly, space missions have been proposed for gravitational-wave detection~\cite{Hogan2011,graham13}, dark-matter exploration~\cite{Tino2019,ElNeaj2020}, and tests of the universality of free fall~\cite{aguilera14,struckmann24,gaaloul25}.
Towards this goal, successive generations of atom interferometers have explored microgravity environments, progressing from ground-based facilities towards orbital platforms~\cite{muntinga13,pelluet25,geiger11,lachmann21,williams24}, with a next-generation of atom-interferometric payloads currently under development~\cite{frye21,leveque23}.

The performance of atom interferometers crucially depends on the choice and quality of the diffraction mechanisms.
For instance, double diffraction naturally arises in configurations without relative motion between the atoms and diffracting laser beams, as encountered under microgravity conditions relevant to space-borne atom interferometry \cite{aguilera14,lachmann21}, as well as in terrestrial configurations employing horizontal retro-reflector geometries~\cite{schubert24, ahlers16}.
In the absence of Doppler shifts, atoms simultaneously couple to two pairs of counter-propagating light fields, enabling symmetric momentum transfers in opposite directions~\cite{giese13,hartmann20a}.
Double diffraction thus yields symmetric interferometer configurations, enabling common-mode noise suppression and intrinsically doubles the phase sensitivity~\cite{giese15,augst26}, while remaining compatible with large-momentum-transfer (LMT) techniques~\cite{ahlers16,gebbe21}.

Double diffraction has been realized using both Bragg~\cite{ahlers16,kuber16} and Raman transitions~\cite{leveque09,malossi10}.
While both transfer momentum to the atoms, Bragg diffraction preserves their internal state~\cite{kozuma99,torii00}, whereas Raman transitions couple different hyperfine levels~\cite{kasevich91,kasevich91b}.
Double Bragg diffraction (DBD) is the established choice for Bose-Einstein condensates (BECs) in space~\cite{lachmann21,williams24}, avoiding internal-state-dependent systematics, although its multi-port character can introduce statistical uncertainties and systematic shifts~\cite{parker16,jenewein22}.
In contrast, Raman diffraction is widely used in precision metrology with thermal atom clouds instead~\cite{peters01,dickerson13}, using velocity-selective pulses to filter narrow velocity classes at the expense of atom number~\cite{kasevich91}.
Double Raman diffraction (DRD) has emerged as a route towards symmetric BEC interferometers~\cite{zhou15, pelluet25}, offering state-selective operations relevant to clock interferometry~\cite{diPumpo21,ufrecht2020} or removal of unwanted atoms using resonant blow-away pulses~\cite{berg15,hartmann20b}.
To date, only isolated demonstrations of the two techniques have been reported, with DRD yet to be implemented with BECs or on space-based platforms~\cite{williams24, pelluet25}, where Raman interferometers have so far employed only double single diffraction~\cite{li25,dan-fang26}.

Here, we present a hybrid approach, in which DBD and DRD are implemented and explored within a common experimental platform, enabling a systematic comparison of their performance and exploitation of their complementary strengths for the first time.
By combining sequences of both techniques with the ultra-narrow velocity distribution of delta-kick-collimated BECs, we use Raman diffraction to selectively alter the internal state of selected Bragg orders.
We apply this concept to realize an efficient composite-pulse beam splitter, where in the limit of sufficient signal-to-noise ratio, the dependency of the transfer efficiency on laser-intensity fluctuations is strongly suppressed. 
We further demonstrate the removal of spurious atoms populating parasitic paths in a symmetric Bragg interferometer, thereby eliminating multipath interference while restoring immunity to internal-state-dependent effects. Our method yields improved precision and accuracy through suppression of technical phase noise and systematic phase shifts at the tens-of-milliradian level, paving the way towards unprecedented precision in future space missions.

\section{Results}\label{sec:2}

\subsection{Bragg and Raman double diffraction}

\begin{figure*}[t]
\centering
\includegraphics[width=1\textwidth]{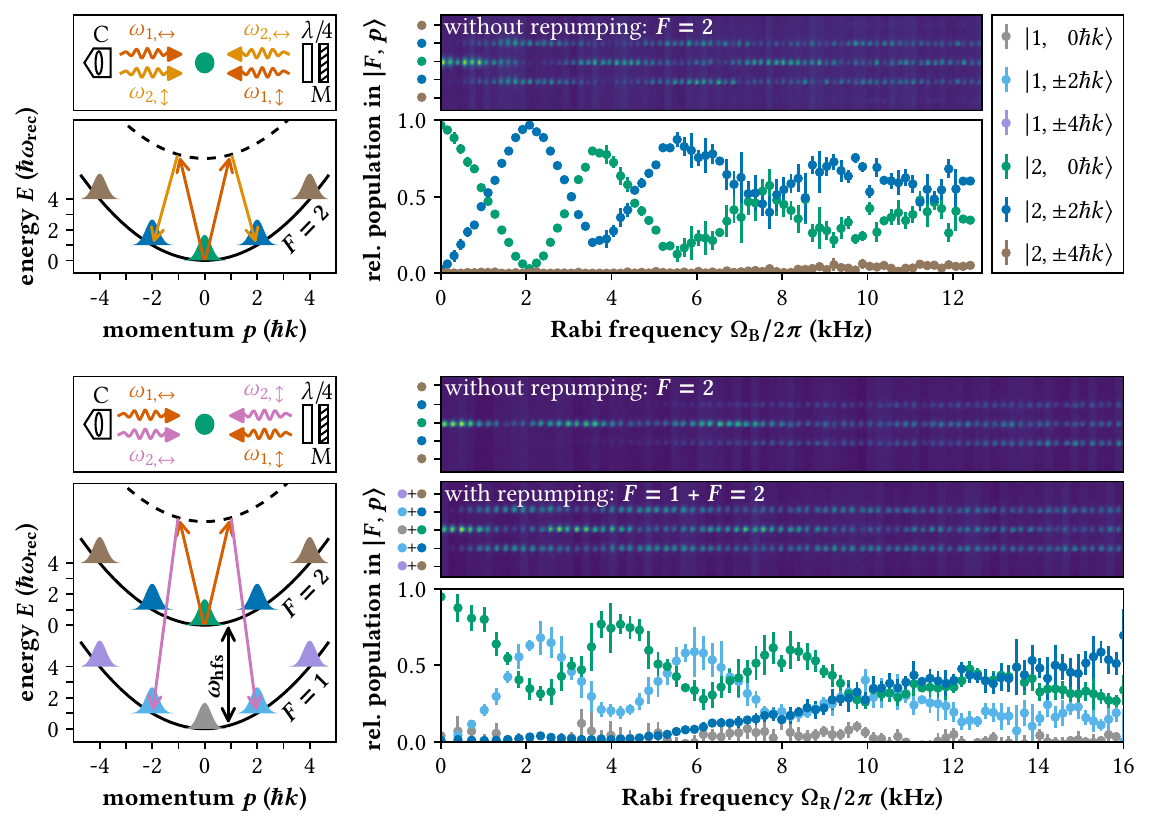}
\caption[Bragg and Raman double diffraction]{
Experimental comparison of Bragg and Raman double diffraction.
\textbf{Left:} Optical configuration and atomic dispersion relation with the relevant frequency and polarization components for Bragg \textbf{(top)} and Raman \textbf{(bottom)} transitions depicted as colored arrows.
The retro-reflector setup comprises a fiber collimator (C), quarter-wave plate ($\lambda/4$), and mirror (M).
\textbf{Right:} Rabi oscillations obtained by scanning the laser intensity for Gaussian-shaped pulses with a temporal width of \SI{37.5}{\micro\second}.
Stacks of absorption images show the coherent population transfer between the momentum components $p=0\hbar k,\pm2\hbar k,\pm4\hbar k$ and hyperfine levels $F=1,2$.
Atoms initially prepared in $F=2$ and transferred to $F=1$ via Raman diffraction are optionally repumped to $F=2$ prior to detection, enabling reconstruction of the relative populations in the motional and electronic states $\ket{F,p}$ (colored dots).
Population transfer to higher momenta, $|p|>2\hbar k$, occurs at larger intensities for Bragg diffraction, whereas these states remain unpopulated for the Raman case.
Instead, a macroscopic population accumulates in the $p=\pm2\hbar k$ momentum components within the initial internal state $F=2$.}\label{fig1}
\end{figure*}

We implement DBD and DRD in the atom-chip device described previously~\cite{zoest10}, initially designed for atom interferometry under microgravity conditions~\cite{ muntinga13}.
The apparatus produces delta-kick collimated $^{87}$Rb BECs containing up to $1.5\times10^4$ atoms prepared in the $\ket{5^{2}S_{1/2},F=2,m_F=0}$ state, with a residual central momentum of $p_0=0.01\hbar k$ and a momentum spread of $\sigma_p=0.03\hbar k$ (\hyperref[sec:43]{\textit{see Methods}}), where $\hbar$ is the reduced Planck constant and $k$ the wave vector of the diffracting light fields.
The optical configuration for atom interferometry is depicted in Fig.~\ref{fig1} (left).
A collimated laser beam of diameter $\SI{3.3}{\milli\meter}$ and a peak intensity of approximately $\SI{0.5}{\watt\per\centi\meter\squared}$ exits a fiber collimator (C) containing two frequency components, $\omega_1$ and $\omega_2$, with distinct linear polarizations $\epsilon_1,\epsilon_2\in\{\leftrightarrow,\updownarrow\}$.
The beam is retro-reflected from a mirror (M) and passes twice through a quarter-wave plate ($\lambda/4)$.
The beam propagates horizontally ($k\perp g$), with the quantization field aligned along the beam propagation axis ($B_0\parallel k$).
The frequency components required for DBD (top) and DRD (bottom) are synthesized by a single laser system (\hyperref[sec:41]{\textit{see Methods}}) and delivered to the common retro-reflector setup through the same optical fiber.
The frequency difference $\Delta\omega=\omega_1-\omega_2$, intensity ratio $I_1/I_2$, and polarization $\epsilon_1, \epsilon_2$ are set by a combination of one electro-optical and two acousto-optical modulators, with the total intensity as well as the temporal shape of the laser pulses $I(t)$ controlled by the latter.

The panels below the optical configuration show the atomic dispersion relation, plotting energy $E$ against momentum $p$, with the relevant optical transitions to couple the internal and external states of the $^{87}$Rb ground-state manifold $\ket{5^{2}S_{1/2},F=1}$ and $\ket{5^{2}S_{1/2},F=2}$.
The two-photon transitions are detuned by approximately $\SI{1}{\giga\hertz}$ from $\ket{5^{2}P_{3/2},F=1}$ to suppress spontaneous emission on the D$_2$ line.
For DBD, the transitions $\ket{F=2,p=0\hbar k}\leftrightarrow\ket{F=2,p=\pm2\hbar k}$ are resonantly driven with a frequency difference $\Delta\omega_{\text{B}}=\omega_{\text{rec}}$ and orthogonal linear  polarizations, $\epsilon_1\perp\epsilon_2$.
Here, $\omega_{\text{rec}}=2\hbar k^2/m=2\pi\cdot\SI{15.1}{\kilo\hertz}$ is the two-photon recoil frequency and $m$ the atomic mass.
For DRD, the transitions $\ket{F=2,p=0\hbar k}\leftrightarrow\ket{F=1,p=\pm2\hbar k}$ are resonantly driven with a frequency difference $\Delta\omega_{\text{R}}=\omega_{\text{hfs}}-\omega_{\text{rec}}$ and parallel linear polarizations, $\epsilon_1\parallel\epsilon_2$, where $\omega_{\text{hfs}}=2\pi\cdot\SI{6.834}{\giga\hertz}$ is the ground-state hyperfine splitting between $\ket{F=2}$ and $\ket{F=1}$.
Note that the individual diffraction processes require different polarizations to prevent crosstalk between co- and counter-propagating pairs of light fields.

The diffraction processes are characterized by measuring the number of atoms $N_{\ket{F,p}}$ in the individual output ports at $p=0\hbar k$, $\pm2\hbar k$, $\pm4\hbar k$ for both hyperfine states $F=1,2$.
The relative population in each motional and electronic state is defined as $\mathcal{P}_{\ket{F,p}}=N_{\ket{F,p}} / \sum_{F\prime}\sum_{p\prime} N_{\ket{F\prime,p\prime}}$.
Atoms in the $\ket{F=2}$ state are detected by absorption imaging using a CCD camera, with the atom numbers extracted from Gaussian fits to the atomic density distributions.
To recover the population in $\ket{F=1}$ solely for readout, an optional repumping pulse transfers Raman-diffracted atoms back into $\ket{F=2}$ prior to detection.
Comparing images acquired with and without repumping then allows reconstruction of $\mathcal{P}_{\ket{F,p}}$ (\hyperref[sec:42]{\textit{see Methods}}).

\subsection{Rabi-like oscillations and parasitic couplings}

To analyze the efficiency and coherence of DBD and DRD, we record Rabi oscillations by scanning the laser-pulse intensity rather than its duration, thereby maintaining a constant momentum acceptance, while also probing the response of the diffraction process to laser-intensity fluctuations.
To suppress simultaneous off-resonant couplings in DBD, we employ Gaussian-shaped pulses with a temporal width of $\sigma_t=\SI{37.5}{\micro\second}$, corresponding to a momentum acceptance set just below the onset of velocity selection, thereby also reducing sensitivity to carrier-phase fluctuations.
To maintain resonance in DRD, the intensity ratio $I_1/I_2$ is set to a fixed value that compensates for the differential AC-Stark shift between the two hyperfine levels (\hyperref[sec:45]{\textit{see Methods}}).

Figure~\ref{fig1} (right) shows the coherent population transfer between the different motional and electronic states $\ket{F,p}$, visualized as stacks of absorption images, from which we deduce the evolution of $\mathcal{P}_{\ket{F,p}}$ as a function of peak Rabi frequency $\Omega$.
The latter is obtained from the intensity scans $I\propto\Omega$ using damped-sinusoidal fits (\hyperref[sec:42]{\textit{see Methods}}) and rescaled such that the first Rabi cycle reaches its peak at $\Omega \sqrt{4\pi}\sigma_t=\pi/2$.
For DBD, we observe Rabi oscillations between $\ket{F=2,p=0\hbar k}$ and $\ket{F=2,p=\pm2\hbar k}$ with a dephasing due to inhomogeneous Rabi frequencies $\Omega_{\text{B}}$ and Doppler detunings arising from spatially varying light fields and the finite momentum width of the atomic ensemble.
At higher intensities, weak population transfer into the off-resonant states $\ket{F=2,p=\pm4\hbar k}$, detuned by $2\omega_{\text{rec}}$, indicates processes beyond the Bragg regime.
In comparison, DRD exhibits similarly damped Rabi oscillations, but now between $\ket{F=2,p=0\hbar k}$ and $\ket{F=1,p=\pm2\hbar k}$. In contrast to DBD, population transfer into the off-resonant state $\ket{F=2,p=\pm4\hbar k}$ remains negligible over the entire scan range of $\Omega_{\text{R}}$, owing to the larger detuning of $4\omega_{\text{rec}}$.
However, a combination of co- and counter-propagating transitions detuned by $\omega_{\text{rec}}$ leads to a macroscopic population in the $\ket{F=2,p=\pm2\hbar k}$ states, as reported previously~\cite{pelluet25}.
Consequently, DRD also requires operation in the Bragg regime~\cite{hartmann20a}, unlike single diffraction, and imposes more stringent demands than DBD on the momentum width of the atomic ensemble and the momentum acceptance of the optical pulses, due to the closer proximity of off-resonant couplings.

\subsection{Beam-splitter comparison}

\begin{figure*}[t]
\centering
\includegraphics[width=1\textwidth]{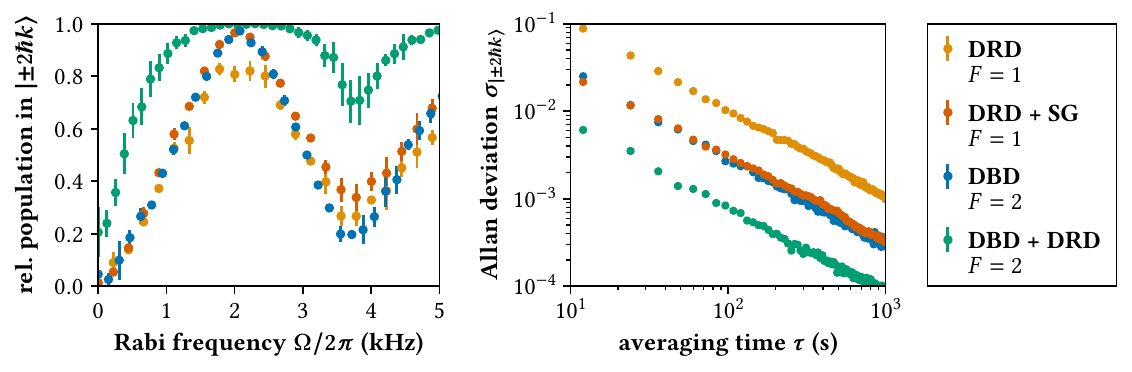}
\caption[Transfer efficiency and temporal stability]{
Transfer efficiency and temporal stability.
Comparison of double diffraction beam splitters using Bragg (DBD), Raman (DRD), or composite pulses (DBD + DRD), with Gaussian-shaped temporal envelope of width \SI{37.5}{\micro\second}.
\textbf{Left:} Intensity scans showing the first Rabi cycle for population transfer from the initial state $F=2,p=0\hbar k$ into the target momentum components $p=\pm2\hbar k$ in the $F=1$ (Raman) and $F=2$ (Bragg) hyperfine levels. The transfer efficiency and temporal stability of each beam splitter are evaluated from repeated measurements at the respective peak transfer.
\textbf{Right:}~Temporal stability quantified by the overlapping Allan deviation as a function of averaging time.
DRD (red) performs similarly to DBD (blue) after removing residual atoms in magnetically sensitive states via Stern-Gerlach~(SG) deflection (orange).
The composite-pulse beam splitter (green) achieves near-unity transfer efficiency and exhibits a broader peak structure, indicating reduced sensitivity to laser-intensity fluctuations, consistent with its improved temporal stability.
}\label{fig2}
\end{figure*}

We therefore restrict the quantitative comparison of the DBD and DRD beam splitters to low intensities corresponding to Rabi frequencies within the first Rabi cycle, as shown in Fig.~\ref{fig2} (left), displaying $\mathcal{P}_{\ket{F,\pm2\hbar k}}$ for $F=2$ in DBD and $F=1$ in DRD.
This first experimental comparison is enabled by the common laser system, beam alignment, and atomic source shared by both techniques, allowing their performance to be evaluated under otherwise identical experimental conditions.
We characterize beam-splitter performance in terms of efficiency and stability, which directly influence the interferometer contrast and technical noise.
The beam-splitter efficiency $\eta_{\ket{\pm2\hbar k}}$ is determined from the mean transfer at the peak of the first Rabi cycle over up to $500$ consecutive shots, while the temporal stability is quantified by the statistical uncertainty and its evolution with averaging time $\tau$, represented by the overlapping Alan deviation $\sigma_{\ket{\pm2\hbar k}}$ in Fig.~\ref{fig2} (right).
For DBD, we obtain an efficiency of $\eta_{\ket{\pm2\hbar k}}=0.97(1)$ and single-shot uncertainty of $\sigma_{\ket{\pm2\hbar k}}=2.5\times10^{-2}$ at an experimental cycle time of our apparatus of $\tau_{\text{c}}=\SI{12}{\second}$.
Upon averaging, the Allan deviation follows the $\tau^{-1/2}$ scaling characteristic of uncorrelated technical noise.
For DRD, we compare performance without and with additional Stern-Gerlach (SG) deflection, which spatially separates the magnetic sublevels $\ket{F=2,m_F}$ before detection (\hyperref[sec:44]{\textit{see Methods}}).
Excluding atoms in magnetically sensitive states with $\ket{m_F\neq0}$, which are detuned from resonance by the linear Zeeman shift, improves the efficiency from $\eta_{\ket{\pm2\hbar k}}=0.85(5)$ to $0.96(2)$ and reduces the single-shot uncertainty from $\sigma_{\ket{\pm2\hbar k}}=8.7\times10^{-2}$ to $2.2\times10^{-2}$.
This indicates that DRD performance is otherwise limited predominantly by the imperfect magnetic-state transfer, a technical limitation of our apparatus.
With SG filtering, DRD achieves performance comparable to DBD, as summarized in Table~\ref{tab1}, reaching the highest beam-splitter efficiency reported for DRD to date, but crucially depends on the removal of spurious magnetic states.

\begin{table}[b]
\caption{
Comparison of double diffraction beam splitters using Bragg (DBD), Raman (DRD), or composite pulses (DBD + DRD), with optional Stern-Gerlach (SG) deflection.
Transfer efficiency $\eta_{\ket{\pm2\hbar k}}$ and single-shot uncertainty $\sigma_{\ket{\pm2\hbar k}}$ obtained from up to $500$ shots taken at the peak of the first Rabi cycle.
}\label{tab1}%
\begin{tabular}{@{}lcccc@{}}
\toprule
 & \textbf{DBD}  & \textbf{DRD}  & \textbf{DRD + SG} & \textbf{DBD + DRD} \\
\midrule
efficiency $\eta_{\ket{\pm2\hbar k}}$     & $0.97(1)$ &$0.85(5)$ & $0.96(2)$   & $0.998(4)$  \\
uncertainty $\sigma_{\ket{\pm2\hbar k}}$   & $2.5\times10^{-2}$  & $8.7\times10^{-2}$ & $2.2\times10^{-2}$   & $6.1\times10^{-3}$  \\
\botrule
\end{tabular}
\end{table}

\subsection{Doppler-selective control of motional and electronic states}

\begin{figure*}[t]
\centering
\includegraphics[width=1\textwidth]{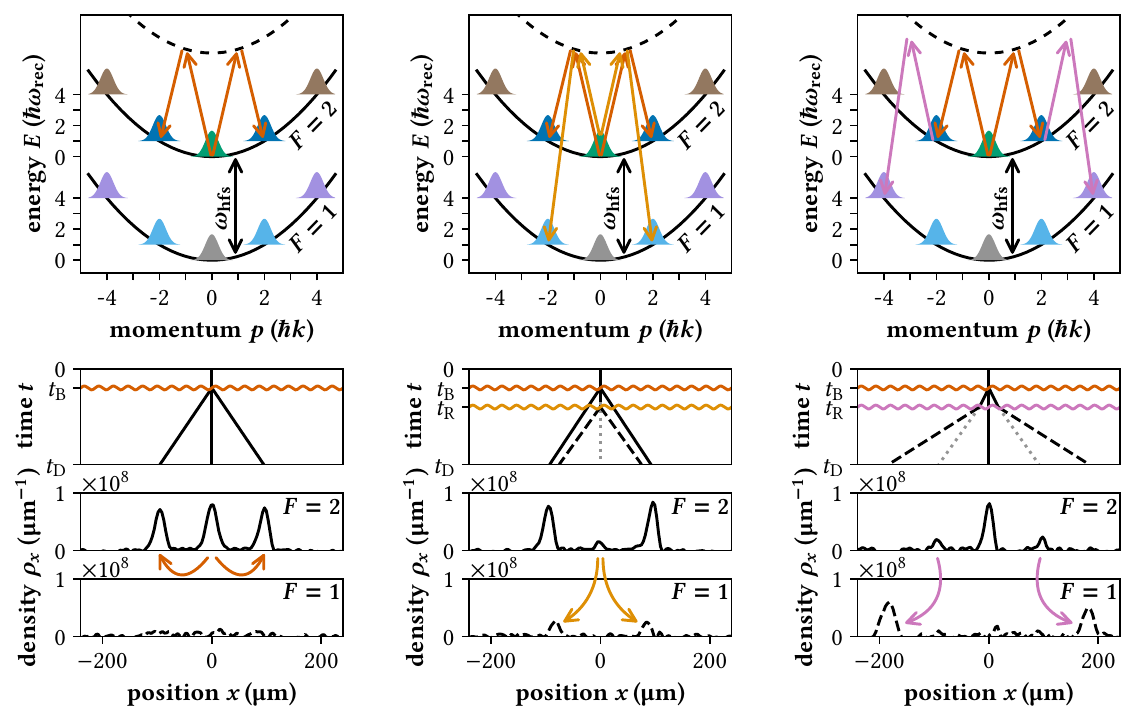}
\caption[Composite light-pulse manipulation]{
Composite light-pulse manipulation.
Efficient manipulation of both external and internal degrees of freedom enables the internal state $F$ of selected momentum components $p$ to be altered selectively.
An initial double Bragg pulse creates a superposition state in $F=2$ with approximately equal populations in the three momentum components $p=0\hbar k,\pm2\hbar k$ \textbf{(left)}.
A subsequent double-Raman pulse transfers the $0\hbar k$ component \textbf{(center)}, while a sequential Raman pulse transfers the $\pm2\hbar k$ components \textbf{(right)}, both from $F=2$ to $F=1$ with additional momentum transfer.
\textbf{Top:}~Atomic dispersion relation with the corresponding double Bragg (orange), double Raman (red), and sequential Raman (pink) transitions indicated by arrows.
\textbf{Bottom:} Space-time diagrams depicting the atomic trajectories of the wave packets (solid and dashed lines) with the timing of the light pulses indicated as wavy lines.
The final density distribution  in the electronic states $F=1,2$ displayed below are reconstructed from absorption images taken without and with additional repumping.
}\label{fig3}
\end{figure*}

Rather than restricting ourselves to DBD or DRD, we investigate manipulations combining both techniques, enabled by the capability to rapidly switch between different settings within an experimental cycle.
Figure~\ref{fig3} displays the dispersion relation with the relevant optical transitions driving DBD and DRD in sequence (top), together with the space-time diagram depicting the timing of the diffraction pulses as wavy lines and the atomic trajectories of the wave packets with their final density distribution in the electronic states $\ket{F=1}$ (dashed lines) and $\ket{F=2}$ (solid lines), obtained from absorption images recorded at times labeled $t_{\text{D}}$ (bottom).
For demonstration, we use an initial DBD pulse applied at time labeled $t_{\text{B}}$, with frequency difference $\Delta\omega_{\text{B}}=\omega_{\text{rec}}$, to create a superposition state in the electronic level $F=2$ with approximately equal population in the momentum components with $p=0\hbar k,\pm2\hbar k$ (left), thereby acting as a tritter~\cite{zeilinger97}, rather than a beam splitter.
A subsequent DRD pulse applied at time $t_{\text{R}}$, with frequency difference $\Delta\omega_{\text{R}}=\omega_{\text{hfs}}-\omega_{\text{rec}}$, resonantly addresses the $\ket{F=2,p=0\hbar k}$ component, altering its electronic state from $\ket{F=2}$ to $\ket{F=1}$ while imparting additional momentum transfer of $\pm2\hbar k$ (center).
In contrast, the initial components $\ket{F=2, p=\pm2\hbar k}$ remain unaffected, thereby demonstrating Doppler-selective control over both internal and external states.
A sequential DRD pulse with the resonance setting $\Delta\omega_{\text{R}}=\omega_{\text{hfs}}-3\omega_{\text{rec}}$ achieves a similar manipulation by targeting the $\ket{F=2,p=\pm2\hbar k}$ components instead (right), demonstrating the feasibility of LMT manipulations with DRD.

We apply the established control in a combined beam-splitter sequence, using the Doppler-selective DRD pulse introduced above to remove residual parasitic atoms in the state $\ket{F=2,p=0\hbar k}$ after an initial DBD pulse, thereby creating a Raman-purified Bragg beam splitter.
As this composite-pulse beam splitter preserves the internal state, we evaluate its performance based on the relative population in the $\ket{F=2,p=\pm2\hbar k}$, normalized to the remaining atom number in $F=2$, as relevant for atom-interferometric applications.
Figure~\ref{fig2} displays $\mathcal{P}_{\ket{2,\pm2\hbar k}}=N_{\ket{2,\pm2\hbar k}} / \sum_{p\prime} N_{\ket{2,p\prime}}$  with $p\prime=0\hbar k,\pm2\hbar k$ as a function of the DBD Rabi frequency $\Omega_{\mathrm{B}}$, while keeping the DRD Rabi frequency $\Omega_{\mathrm{R}}$ fixed at the value corresponding to its peak transfer to achieve optimal purification.
Compared to the individual DBD and DRD beam splitters, the composite pulse achieves a transfer efficiency of nearly unity, $\eta_{\ket{\pm2\hbar k}}=0.998(4)$, and exhibits a broader peak structure, indicating reduced sensitivity to laser-intensity fluctuations. This suppression is further evidenced by a single-shot uncertainty that is lower by half an order of magnitude, reaching $\sigma_{\ket{\pm2\hbar k}}=6.1\times10^{-3}$.

\subsection{Double Bragg interferometry with Raman purification}

\begin{figure*}[t]
\centering
\includegraphics[width=1\textwidth]{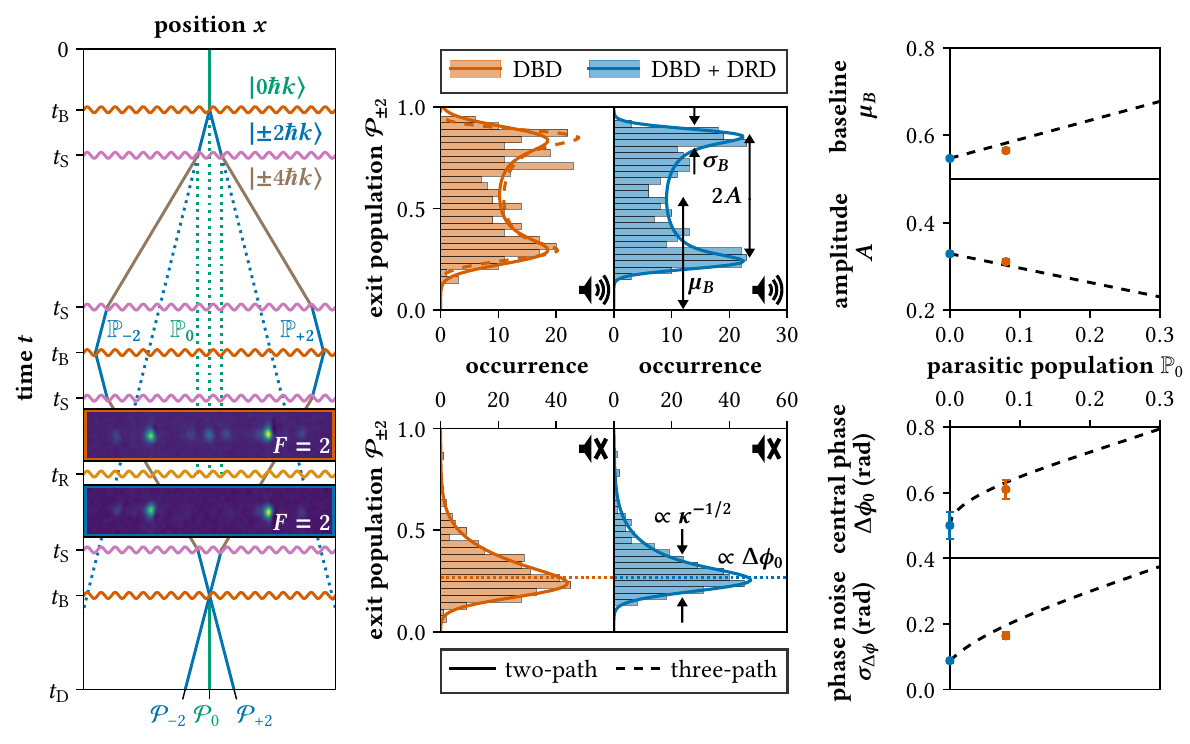}
\caption[Double Bragg interferometry with Raman purification]{
Double Bragg interferometry with Raman purification.
\textbf{Left:} Space-time diagram of a symmetric Bragg interferometer with $\Delta p=8\hbar k$ momentum separation.
Atomic trajectories are shown as solid lines, with the timing of the double and sequential Bragg pulses (orange, pink) and optional double Raman pulse (orange) indicated by wavy lines.
Spurious atoms from losses at the initial beam splitter or sequential pulse evolve along parasitic paths (dotted lines), removable from $F=2$ via Raman purification, as shown by the two absorption images.
\textbf{Center:} Statistical analysis of the Bragg (orange) and Raman-purified Bragg (blue) interferometers with auxiliary vibrational noise induced by a loudspeaker \textbf{(top)} and ambient vibrational noise only \textbf{(bottom)}.
Fits of the probability density $\mathcal{P}_{\pm2}$ for detecting atoms in the interferometer exit ports $p=\pm2\hbar k$ assume a sinusoidal fringe of a two-path interferometer (solid lines) with a uniform \textbf{(top)} or a von Mises phase distribution \textbf{(bottom)}, yielding the oscillation amplitude $A$, baseline offset $\mu_B$, and technical noise $\sigma_{B}$ \textbf{(top)}, and the central phase estimates $\Delta\phi_0$ and concentration parameters $\kappa$ \textbf{(bottom)}.
The extracted phase estimates are indicated by dotted lines.
The data obtained with the parasitic path is additionally fitted with the three-path model to calibrate the parasitic coupling strength $\eta\sin\bar \phi$ (dashed line).
\textbf{Right:} Comparison of experimental results (data points) with the predictions of the three-path model (dashed lines), accounting for parasitic population $\mathbb{P}_0$ originating from the initial beam splitter and mixed into the interferometer output port by an imperfect beam recombiner. From top to bottom, the comparison shows the modification of (i) the baseline offset $\mu_B$, (ii) oscillation amplitude $A$, (iii) central phase $\Delta\phi_0$, and (iv) phase noise $\sigma_{\Delta\phi}=\sigma_B/A$ as a function of $\mathbb{P}_0$ in the central $p=0\hbar k$ path.
}\label{fig4}
\end{figure*}

Next, we apply the composite light-pulse approach in a symmetric atom interferometer to remove unwanted atoms from parasitic interferometer paths using Doppler-selective DRD pulses.
The symmetric Mach-Zehnder interferometer itself is formed exclusively using sequential DBD pulses, such that the interfering wave packets remain in a single internal state throughout the sequence.
Figure~\ref{fig4} (left) displays the space-time diagram of the interferometer, depicting the atomic trajectories of the wave packets in the $\ket{F=2}$ state as solid lines and the timing of the diffraction pulses as wavy lines.
Three DBD pulses with frequency difference $\Delta\omega_{\text{B}}=\omega_{\text{rec}}$ are applied at times labeled $t_{\text{B}}$ to split, redirect and recombine the wave packets with a momentum separation of $\Delta p=4\hbar k$.
Additional sequential DBD pulses with $\Delta\omega_{\text{B}}=3\omega_{\text{rec}}$, applied at times labeled $t_{\text{S}}$, further increase the momentum separation between the interferometer arms to $\Delta p=8\hbar k$.
The pulses are separated by $\SI{100}{\micro\second}$ intervals, and the total duration between the initial beam splitter (BS) and beam recombiner (BR), $2T=\SI{7.6}{\milli\second}$, is limited by the time required for atoms to traverse the laser beam.

The finite beam size results in light-field inhomogeneities across the atomic ensemble.
Consequently, imperfect transfer efficiencies leave a residual population in the initial momentum class after the initial beam splitter and mirror.
In our case, this population is $\mathbb{P}_{0}=0.08$ and propagates along parasitic interferometer paths, as indicated by dotted lines.
Some of these atoms are coherently mixed into the interferometer output ports $\mathcal{P}_0,\mathcal{P}_{\pm2}$ by the likewise imperfect beam recombiner, which deviates from an ideal $\pi/2$ pulse by a pulse-area error of $\epsilon=0.14$, calibrated with all preceding pulses disabled.
Such parasitic-path coupling introduces systematic phase shifts and increases phase uncertainty (\hyperref[sec:46]{\textit{see Methods}}).
To mitigate these effects, an optional DRD pulse with frequency difference $\Delta\omega_{\text{R}}=\omega_{\text{hfs}}-\omega_{\text{rec}}$ removes unwanted atoms in $p=0\hbar k$ from the $\ket{F=2}$ state.
The pulse is applied at time $t_{\text{R}}$, when the interferometer arms are maximally separated by $\Delta p=8\hbar k$, thereby reducing crosstalk with the desired wave packets in $p=\pm4\hbar k$.
Two absorption images, recorded without and with the DRD pulse, illustrate the removal of unwanted atoms in the central paths through Raman purification.

While the symmetric interferometer suppresses laser phase noise, this also prevents the laser phase during the recombination pulse from being used to scan the interferometric fringe.
Instead, we subject the retro-reflector mirror to auxiliary vibrational noise induced by a loudspeaker and statistically evaluate the interferometer response without and with Raman purification.
To this end, we fit probability-density functions (PDFs) based on two- and three-path fringe patterns to the histograms obtained from 300 consecutive shots.
Bootstrapping with $40$ samples is used to estimate the statistical means and uncertainties of the fit parameters (\hyperref[sec:47]{\textit{see Methods}}) with the main results derived from these fits summarized in Table~\ref{tab2}.

\begin{table}[b]
\caption{
Comparison of the double Bragg interferometer without (DBD) and with Raman purification (DBD + DRD).
The interferometric contrast $\mathcal{C}$ and technical phase noise $\sigma_{\Delta\phi}$ are obtained from fits of the probability densities using a two-path model assuming a uniform phase distribution, whereas the phase estimates $\Delta\phi_0$ derive from the same model but assuming a von Mises phase distribution.
}
\label{tab2}
\begin{tabular*}{0.695\textwidth}{@{\extracolsep{\fill}}lccc@{}}
\toprule
& $\mathcal{C}=A/\mu_{B}$ & $\sigma_{\Delta\phi}=\sigma_B/A$ & $\Delta\phi_0$ \\
\midrule
\textbf{DBD} & $0.55(1)$ & $\SI{0.16(1)}{\radian}$ & $\SI{0.61(3)}{\radian}$ \\
\textbf{DBD + DRD} & $0.60(1)$ & $\SI{0.09(1)}{\radian}$ & $\SI{0.50(4)}{\radian}$ \\
\bottomrule
\end{tabular*}
\end{table}

Figure~\ref{fig4} (top) displays the probability densities $\mathcal{P}_{\pm2}$ for detecting atoms in the interferometer output ports at $p=\pm2\hbar k$ under auxiliary noise, for which the phase noise exceeds $2\pi$.
Assuming a uniform phase distribution, we fit bimodal PDFs (solid lines) to the histograms of the DBD interferometer without (orange) and with (blue) additional DRD pulse.
The PDFs are based on the convolution of the sinusoidal fringe of an ideal two-path interferometer, with signal amplitude $A$, and Gaussian baseline-noise distribution of width $\sigma_B$ centered around the mean $\mu_B$.
In comparison, the Raman-purified interferometer exhibits a clearer two-peak structure, with increased $A$ and decreased $\mu_B$ and $\sigma_B$.
Accordingly, the observed contrast $\mathcal{C}=A/\mu_B$ improves from $0.55(1)$ to $0.60(1)$, an increase of approximately $\SI{10}{\percent}$, while the technical phase noise $\sigma_{\Delta\phi}=\sigma_B/A$ lowers by factor of $2$, from $\SI{0.16(1)}{\radian}$ to $\SI{0.09(1)}{\radian}$.

Figure~\ref{fig4} (bottom) displays the probability densities $\mathcal{P}_{\pm2}$ with the interferometer operated under ambient vibrational noise only, corresponding to phase noise of less than $2\pi$.
We again fit bimodal PDFs to the histograms, now assuming a von Mises phase distribution with concentration parameter $\kappa$ around the central interferometer phase $\Delta\phi_0$, which is set by the residual projection of gravitational acceleration onto the interferometer axis (\hyperref[sec:43]{\textit{see Methods}}).
The estimated central phase shifts from \mbox{$\Delta\phi_0=\SI{0.61(3)}{\radian}$} without Raman purification to $\SI{0.50(4)}{\radian}$ with purification, consistent with the suppression of a systematic phase shift of $\delta\phi=\SI{110(50)}{\milli\radian}$.

However, parameters extracted from fits without Raman purification cannot be interpreted directly as interferometric contrast or differential phase, since the fit assumes an ideal two-path fringe pattern. In fact, a parasitic population in the central path $\mathbb{P}_0$ gives rise to a beating pattern in the interferometer exit ports $\mathcal{P}_{\pm2}$, as predicted by our three-path model (\hyperref[sec:46]{\textit{see Methods}}). The parasitic contribution not only modifies the primary interference parameters but also breaks the symmetry of the probability density, capturing the asymmetry observed in the histograms without Raman purification (orange dashed lines). The three-path fit is used to calibrate the model, with a parasitic coupling strength $\eta\sin\bar \phi=0.056(6)$ that depends on the mean phase $\bar \phi$ and the coherent overlap $\eta$ between the central path and one of the outer paths.

Figure~\ref{fig4} (right) compares the experimental results obtained from the bimodal PDFs (data points) with the prediction of the three-path model (dashed lines). For non-vanishing $\mathbb{P}_0$, the baseline shifts by approximately $\mathbb{P}_0/2$, as the recombiner sends the central path population into the two outer ports. The oscillation amplitude is reduced by a factor $1-\mathbb{P}_0$, since atoms in the central path do not contribute to the primary interference signal. Together with the beating term, these modifications increase the phase uncertainty and give rise to systematic phase shifts as $\mathbb{P}_0$ increases.

\section{Discussion}\label{sec:3}

We investigated double Bragg diffraction (DBD) and double Raman diffraction (DRD) with delta-kick-collimated Bose-Einstein condensates (BECs), establishing their complementary capabilities within a single apparatus for versatile control of the atoms' internal and external degrees of freedom. 
While DBD generally provides superior performance in terms of suppressing distinct off-resonant couplings, DRD becomes competitive in the Bragg regime, as long as unwanted magnetically sensitive states are removed.
By combining both techniques, we realized a composite-pulse beam splitter with near-unity transfer efficiency and reduced sensitivity to laser-intensity fluctuations.
We further demonstrated the combined approach in a symmetric Bragg interferometer, where Raman diffraction removes atoms from parasitic interferometer paths, reducing phase noise and systematic phase shifts and increasing contrast at the expense of atom number.

Our Raman-purified Bragg beam splitter achieves comparable performance to that reported for adiabatic-rapid passage (ARP) techniques previously applied to single Bragg diffraction~\cite{kovachy12} or Floquet atom optics~\cite{wilkason22}.
Moreover, our approach may complement proposed detuning-control protocols for double Bragg diffraction, which aim to suppress detrimental polarization errors and Doppler shifts~\cite{li24,li26}. 
Raman purification also offers several advantages over previous and proposed techniques for suppressing multipath interference. 
Unlike symmetric interferometer schemes employing double Raman transitions followed by resonant blow-away pulses~\cite{leveque09}, our approach relies on Doppler-selective rather than internal-state-selective manipulations. 
This allows atoms to be removed from parasitic paths irrespective of their internal state, enabling purification in both higher-order Raman~\cite{hartmann20b} and Bragg interferometry. 
Previous approaches to mitigating multipath interference in Bragg interferometry have relied on dichroic-mirror pulse schemes~\cite{kirsten-siemss23,pfeiffer25}, which are restricted to specific diffraction orders, or on destructive interference~\cite{beguin23,wang24}, which requires a large number of pulses. 
Compared with schemes that mimic symmetric interferometers via sequential Raman pulses with wave-vector reversal~\cite{berg15}, our approach provides genuinely symmetric configurations with common-mode suppression, and
preserves the internal state for the interfering wave packets, avoiding internal-state-dependent systematic effects. 

Following previous theoretical studies~\cite{giese13,hartmann20a}, our experimental results demonstrate that DRD with delta-kick-collimated BECs becomes competitive with DBD~\cite{ahlers16,gebbe21} when operated in the limit of long pulses and low intensities, overcoming previous limitations associated with thermal atom sources~\cite{malossi10,pelluet25}. 
This establishes efficient DRD for scaling to large momentum transfers (LMTs) through sequential and higher-order Raman processes~\cite{hartmann20b}, as well as for implementing schemes sensitive to potential violations of both the universality of free fall and the gravitational redshift through simultaneous state changes in both interferometer arms~\cite{ufrecht2020,diPumpo21}. The suppression of multipath interference may help achieve the target sensitivities and accuracies of BEC-based atom interferometers proposed or under development for future space missions~\cite{aguilera14,frye21,leveque23}. Our combined method to this end requires only a modest increase in laser-system and optical-setup complexity compared with standalone DBD or DRD implementations, an important advantage for future space missions, where simplicity and robustness are essential~\cite{abend23}. Conversely, the ability to deliberately control multipath interference could also enable a potential test of Born's rule~\cite{kanthak25}.

\section{Methods}\label{sec:4}

\subsection{Light synthesis for Bragg and Raman diffraction}\label{sec:41}

\begin{figure*}[t]
\centering
\includegraphics[width=1\textwidth]{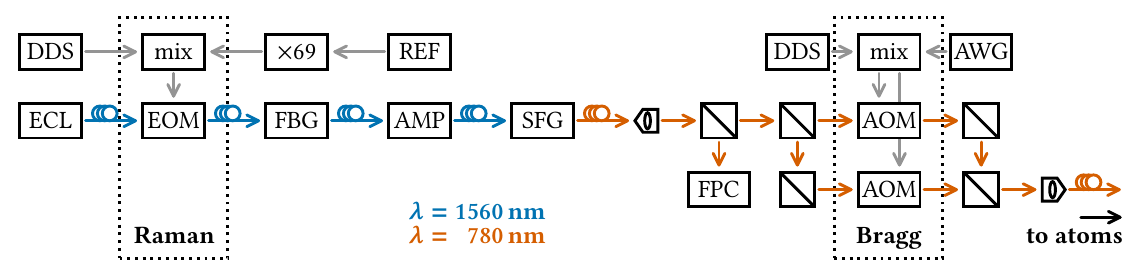}
\caption[Electro-optical setup diagram]{
Electro-optical setup diagram of the light synthesis for Bragg \& Raman double diffraction.
Electro-optical modulation (EOM) of the light emitted by the external-cavity laser (ECL) with subsequent filtering of the unwanted sideband using a fiber Bragg grating (FBG) generates two frequency components with \si{\giga\hertz} detuning and parallel polarization.
The carrier and remaining sideband are amplified (AMP) and frequency-doubled via sum-frequency generation (SFG), and their relative intensities are monitored by a Fabry-P\'erot cavity (FPC).
A second modulation stage with two independent acousto-optical modulators (AOMs) creates two frequency components with \si{\kilo\hertz} detuning and orthogonal polarization before being fed to the experiment via polarization maintaining fiber.
The modulators are controlled by radio-frequency signals generated by direct-digital synthesizers (DDSs), optionally combined with a microwave signal derived from multiplication of a stable $\SI{100}{\mega\hertz}$ reference (REF) by a factor of $69$, or with waveforms from an arbitrary waveform generator (AWG) to produce laser pulses with Gaussian-shaped temporal envelopes.
}\label{fig5}
\end{figure*}

For atom interferometry, we employ a frequency-doubled fiber laser system that generates the frequency and polarization components required for DBD and DRD. 
An overview of the electro-optical setup is shown in Fig.~\ref{fig5}. 
The light source is an external-cavity laser (ECL, \texttt{SFL1550P-CUS-1560.5NM, Thorlabs}) emitting at the telecom wavelength $\lambda=\SI{1550}{\nano\meter}$. 
The light is subsequently amplified by a fiber amplifier (AMP, \texttt{CEFA-C-BO-HP, Keopsys}), wavelength-converted to $\lambda=\SI{780}{\nano\meter}$ via sum-frequency generation (SFG, \texttt{WH-0780-000-F-B-C, NTT Electronics}), and then coupled into a free-space optical setup.

A key advantage of the system is the two-stage modulation scheme, which allows both Bragg and Raman transitions to be driven flexibly without hardware modifications, requiring only changes in the electronic sequence. 
For DRD, a fiber-coupled electro-optical modulator (EOM, \texttt{MPZ-LN-10, iXblue Photonics}) generates the required sidebands with frequency separation on the $\si{\giga\hertz}$ scale and parallel polarizations, before frequency doubling. 
A fiber Bragg grating (FBG, \texttt{TFN-1560.482-N6.8-IL3.5-20-C1P-C, TeraXion}) provides single-sideband filtering, while a Fabry-P\'erot cavity (FPC, \texttt{SA210-5B, Thorlabs}) is used to monitor the sideband-intensity ratio.
For DBD, two free-space acousto-optical modulators (AOMs, \texttt{MT80-A1.5-VIS, AA Opto Electronic}) generate the frequency components with separation on the $\si{\kilo\hertz}$ scale, after frequency doubling. 
These components are combined with orthogonal polarizations before being coupled into a polarization-maintaining fiber for delivery to the experiment.

The modulators are driven by radio-frequency signals generated by custom-built devices incorporating direct-digital synthesizers (DDSs, \texttt{AD9958, Analog Devices}). 
For DRD, the DDS output controlling the EOM is combined with a $\SI{6.9}{\giga\hertz}$ microwave signal derived through a frequency-multiplication chain ($\times69$, \texttt{GMU69124LN, RUPPtronik}) from a stable $\SI{100}{\mega\hertz}$ reference (REF, \texttt{DLR-100-50G, Wenzel Associates}), while the DDS output driving one AOM is mixed with an arbitrary waveform generator (AWG, \texttt{ArbStudio 1104, Teledyne Lecroy}) waveform for pulse shaping. For DBD, both AOMs are driven by DDS signals mixed with AWG waveforms, while no microwave signal is applied to the EOM.

\subsection{Reconstruction of the relative population}\label{sec:42}

For DRD, the relative populations in the different hyperfine states $\ket{F=1}$ and $\ket{F=2}$ are reconstructed by comparing data obtained from images recorded with and without repumping. Unlike for DBD, shot-to-shot fluctuations and drifts in the atom number therefore cannot be accounted for by normalizing the measured populations to the total atom number in individual images, $\mathcal{P}_{\ket{2,p}}=N_{\ket{2,p}}/\sum_{p\prime}N_{\ket{2,p\prime}}$. 
For each detection scheme, we average three repeated scans of the laser intensity $I$, acquired with repumping, yielding $N_{\ket{\{1,2\},p}}$ as the sum of the populations of both internal states, and without repumping pulse, yielding $N_{\ket{2,p}}$. 

We first fit the mean atom number in $F=2$ and $p=\pm2\hbar k$ to the function
\begin{equation}
    N_{\ket{2,\pm2\hbar k}} = N_{2,2} \left[1-\cos (I \tau_{2,2})\right]/2\text{,}
\end{equation}
to quantify leakage into the parasitic state detuned by $\omega_{\text{rec}}$, with effective coupling $\tau_{2,2}$ and amplitude $N_{2,2}$ as fit parameters. 
In the absence of Raman diffraction, at $I=0$, we expect $N_{\ket{\{1,2\},p}}$ and  $N_{\ket{2,p}}$ to be equal; however, fluctuations in atom number lead to deviations from this condition. 
We enforce this equality for $p=0\hbar k$ by fitting to both data the functions 
\begin{equation}
N_{\ket{j,0\hbar k}} = N_{j,0}\left[1+\ee^{-\Gamma_{j,0}  I}\cos(I \tau_{j,0})\right]/2 -N_{2,2}\left[1-\cos(I \tau_{2,2})\right]/2\text{,} 
\end{equation}
for $j= \{1,2\}$ and $j=2$, extracting $N_{j,0}$, $\tau_{j,0}$, and $\Gamma_{j,0}$, and define the scaling parameter $\alpha = N_{2,0} /N_{\{1,2\},0}$.

Laser-intensity drifts between scans further affect the range of the Rabi oscillations. 
We therefore calibrate each intensity axis, $I\propto\Omega_{\text{R}}$, individually, as described in the main text, before interpolating the data on a common grid. Shot-to-shot fluctuations are then accounted for by normalizing the reconstructed population to the sum of atoms from both images, $N_{\text{tot}}=\sum_{p\prime}\left(\alpha N_{\ket{\{1,2\},p\prime}}+ N_{\ket{2,p\prime}}\right)$.
The relative populations are subsequently determined as $\mathcal{P}_{\ket{1,p}}=\left(\alpha N_{\ket{\{1,2\},p}}- N_{\ket{2,p}}\right)/N_\text{{tot}}$ and $\mathcal{P}_{\ket{2,p}}= 2N_{\ket{2,p}}/N_\text{{tot}}$.

\subsection{Elimination of Doppler shifts}\label{sec:43}

\begin{figure*}[t]
\centering
\includegraphics[width=1\textwidth]{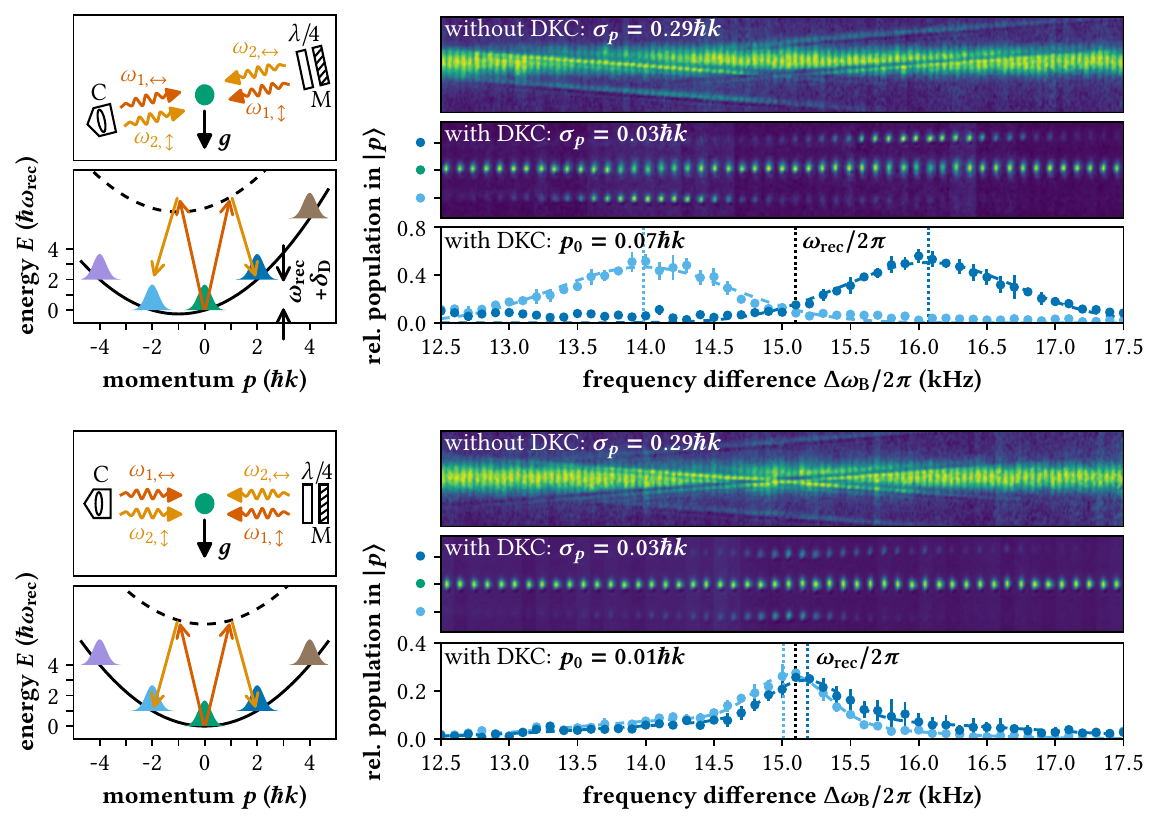}
\caption[Elimination of detrimental Doppler-shifts]{
Elimination of detrimental Doppler-shifts.
\textbf{Left:} Optical configuration and atomic dispersion relation with the relevant frequency and polarization components for double Bragg diffraction in case of misaligned \textbf{(top)} and horizontally aligned interferometer beams \textbf{(bottom)}.
A non-vanishing projection of the gravitational acceleration $g$ onto the interferometer axis breaks the symmetry of the diffraction process due to the Doppler-shift $\delta_{\text{D}}$.
\textbf{Right:} Bragg spectroscopy obtained by scanning the frequency difference $\Delta\omega_{\text{B}}=\omega_1 -\omega_2$ for Gaussian-shaped pulses with a temporal width of $\sigma_t=\SI{625}{\micro\second}$.
Stacks of absorption images show the spectral response of a Bose-Einstein condensate to Bragg diffraction, with and without delta-kick collimation (DKC).
Without DKC, the finite momentum acceptance of the Bragg pulse addresses only selected velocity classes, producing a hole in the density distribution of the undiffracted atoms.
The relative population in the momentum components \mbox{$p=\pm2\hbar k$} is extracted from the measurements with DKC (colored dots).
Two single-diffraction resonances are observable in case of misaligned beams \textbf{(top)}, whose spectral separation and spread are measures for the relative motion $p_0$ and momentum width $\sigma_p$ of the atomic ensemble.
For horizontal alignment \textbf{(bottom)}, the resonance shift nearly vanishes, enabling symmetric double diffraction.
}\label{fig6}
\end{figure*} 

In DBD, any residual momentum $p_0$ along the beam-splitting direction, for example acquired through gravitational acceleration $g$, induces Doppler shifts $\delta_{\text{D}}=2k\cdot p_0/m$ that break the symmetry of the diffraction process. 
This effect is illustrated in Fig.~\ref{fig6} (left), which contrasts the optical configuration and atomic dispersion relation for misaligned (top) and horizontally aligned interferometer beams (bottom). 
To eliminate these Doppler shifts, we perform Bragg spectroscopy to probe the momentum distribution of the atomic ensemble.
We use velocity-selective Bragg pulses with a temporal width $\sigma_t=\SI{625}{\micro\second}$, and scan the frequency difference $\Delta\omega_{\text{B}}$ over the expected Bragg resonance, while keeping the intensity constant at a pulse area smaller than $\pi/2$. 

Fig.~\ref{fig6} (right) displays stacks of absorption images, illustrating the spectral response of BECs to Bragg diffraction without and with DKC, corresponding to momentum widths of $\sigma_p=0.29\hbar k$ and $0.03\hbar k$, respectively. 
Without DKC, velocity-selective diffraction produces a hole in the density distribution of undiffracted atoms. 
Scanning $\Delta\omega_{\text{B}}$ reveals a spatial pattern, whose symmetry provides a sensitive measure of the alignment of the laser beams with respect to gravity. 
With DKC, we determine the relative population $\mathcal{P}_{\ket{F,p}}$ in $F=2$ for each momentum component $p=\pm2\hbar k$ as a function of $\Delta\omega_{\text{B}}$ (data points). 
Double-Gaussian fits account for the bimodal spectrum of the thermal and condensed fractions (dashed lines), allowing us to determine the resonance positions (dotted lines).

As clearly visible, misaligned interferometer beams effectively result in single diffraction. 
For each component $p=\pm2\hbar k$, two resonances are observed at $\Delta\omega_{\text{B}}=\omega_{\text{rec}}\pm \delta_{\text{D}}$, whose spectral separation of $2\delta_{\text{D}}$ corresponds to a central momentum of $p_0=0.07\hbar k$. 
In comparison, horizontal alignment yields nearly coincident resonances, corresponding to $p_0=0.01\hbar k$. 
This residual momentum is consistent with the projection of gravitational acceleration onto the beam axis, $a=\SI{2.76}{\milli\meter\per\second\squared}$, acting during the $\SI{21.3}{\milli\second}$ interval between release from the initial trap and application of the Bragg pulse.

\subsection{Suppression of magnetic Zeemann shifts}\label{sec:44}

\begin{figure*}[t]
\centering
\includegraphics[width=1\textwidth]{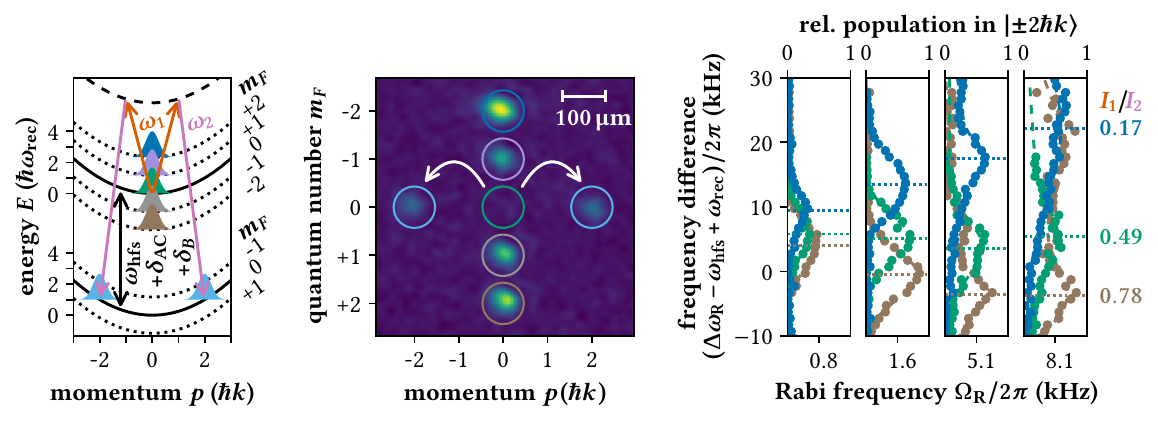}
\caption[Suppression of magnetic Zeeman and differential AC-Stark shifts]{
Suppression of magnetic Zeeman and differential AC-Stark shifts.
\textbf{Left:} Atomic dispersion relation including the relevant electronic and magnetic sublevels $\ket{F,m_F}$, subject to differential AC-Stark shifts, $\delta_{\text{AC}}$, and magnetic Zeeman shifts, $\delta_B$.
Double Raman diffraction couples the magnetically insensitive $m_F=0$ states.
\textbf{Center:} Absorption image illustrating a deliberately incomplete magnetic-state transfer, with population distributed across all magnetic sublevels.
Stern-Gerlach deflection, combined with repumping prior to detection, enables spatial resolution of the magnetically deflected and Raman-diffracted atoms.
Only the $m_F=0$ state is resonantly addressed, while the $m_F\neq0$ states remain off-resonant due to the linear Zeeman shift.
\textbf{Right:} Raman spectroscopy obtained by scanning the frequency difference $\Delta\omega_{\text{R}}=\omega_1-\omega_2$ for Gaussian-shaped pulses with a temporal width of \mbox{$\sigma_t=\SI{37.5}{\micro\second}$}.
The displayed Raman spectra correspond to four different light intensities, each showing three sideband-intensity ratios $I_1/I_2$.
The intensity-dependent resonances reveal the AC-Stark shift for sideband ratios $I_1/I_2=0.17$ and $0.78$, which nearly vanishes for selected ratio of $I_1/I_2=0.49$.
}\label{fig7}
\end{figure*} 

In DRD, the distinct internal states $\ket{F,m_F}$ experience differential energy shifts, including differential AC-Stark shifts $\delta_{\text{AC}}$ and magnetic Zeeman shifts $\delta_{B}$, as illustrated in Fig.~\ref{fig7} (left). 
These shifts modify the Raman resonance condition to $\Delta\omega_{\text{R}}=\omega_{\text{hfs}}-\omega_{\text{rec}}+\delta_{\text{AC}}+\delta_{B}$. 
For example, in the presence of our quantization field $B_0=\SI{3.5}{\gauss}$, the magnetic sublevels characterized by the quantum number $m_F$ exhibit first-order linear Zeeman shifts of $\SI{0.7}{\mega\hertz\per\gauss}$ relative to each other (dotted lines).

To suppress Zeeman shifts, we transfer the population from the initial $\ket{F=2,m_F=2}$ state into the magnetically insensitive state $\ket{F=2,m_F=0}$ via an adiabatic rapid passage (ARP). 
The frequency difference of the Raman light fields, $\Delta\omega_{\text{R}}$, is then chosen to resonantly couple $\ket{F=2,m_F=0,p=0\hbar k}$ to $\ket{F=1,m_F=0,p=\pm2\hbar k}$ (solid lines). 
However, the efficiency of the magnetic-state transfer is limited to approximately $\SI{90}{\percent}$ by technical imperfections of our apparatus. 
To circumvent this limitation, we employ Stern-Gerlach (SG) deflection using a vertical magnetic-field gradient to spatially separate the magnetic sublevels, as illustrated in Fig.~\ref{fig7} (center). 
The absorption image, recorded with an additional repumping pulse before detection, shows a deliberately incomplete state transfer, with population distributed across all magnetic sublevels with $m_F=0,\pm1,\pm2$ (circles). 
Raman diffraction transfers momentum $\pm2\hbar k$ only for atoms in the $\ket{m_F=0}$ state (arrows).

\subsection{Compensation of differential AC-Stark shifts}\label{sec:45}

The hyperfine structure is further subject to AC-Stark shifts induced by the coupling light fields, causing the Raman resonance to depend on the laser intensity. 
To characterize the differential energy shifts, we perform Raman spectroscopy using Gaussian-shaped pulses with a temporal width of $\sigma_t=\SI{37.5}{\micro\second}$ at four different intensities, corresponding to peak Rabi frequencies of $\Omega_{\text{R}}=2\pi\cdot(0.8\,,1.6\,,5.1\,,8.1)\,\si{\kilo\hertz}$.

Fig.~\ref{fig7} (right) displays the resulting spectra for three selected sideband-intensity ratios $I_1/I_2=0.17,\,0.49,\,0.78$, with the relative population $\mathcal{P}_{\ket{F,p}}$ in $F=\{1,2\}$ and $p=\pm2\hbar k$ determined as a function of $\Delta\omega_{\text{R}}$ (data points). 
Double-Gaussian fits account for resonance distortions due to inhomogeneous Rabi flopping and off-resonant transitions at higher laser intensities (dashed lines), allowing us to determine the resonance positions (dotted lines). 
The measured resonances reveal an intensity-dependent differential AC-Stark shift for sideband-intensity ratios $I_1/I_2=0.17$ and $0.78$, whereas this shift nearly vanishes for the selected ratio $I_1/I_2=0.49$, providing AC-Stark compensation. 
The common residual offset is consistent with a second-order Zeeman shift.

\subsection{Three-path fringe pattern}\label{sec:46}

The state immediately before the beam recombination process takes the form $\ket{\psi}= \ee^{\ii \varphi_{+2}}\ket{\psi_{+2}}+\ee^{\ii \varphi_{0}}\ket{\psi_{0}}+\ee^{\ii \varphi_{-2}}\ket{\psi_{-2}}$, where the accumulated phases of the components $\ket{\psi_j}$, carrying the momentum $j\hbar k$ with $j=0,\pm2$, are incorporated in the respective phase factors $\varphi_j$. 
In addition to the desired population in the interferometer arms $\mathbb{P}_{\pm2} =\braket{\psi_{+2}|\psi_{+2}} + \braket{\psi_{-2}|\psi_{-2}}$, a parasitic population $\mathbb{P}_0=\braket{\psi_0|\psi_0}$ is considered, arising from losses of the initial beam splitter operation.
The populations are normalized according to $1 = \mathbb{P}_0 + \mathbb{P}_{\pm2}$. 
The mutual coherence between the wave packets is characterized by the magnitudes of their corresponding overlaps, quantified by the parameters $\mathcal{C}_0$ and $\eta_0$, with $\left|\braket{\psi_{-2}|\psi_{+2}}\right|=\mathcal{C}_0\, \mathbb{P}_{\pm2}/2$ describing the coherence
between the two interferometer arms, and $\left|\braket{\psi_{+2}|\psi_0}\right|=\left|\braket{\psi_{-2}|\psi_0}\right|=\eta_0\sqrt{\mathbb{P}_0\mathbb{P}_{\pm2}} /2$ the coherence
between the central path and each of the outer paths, assuming equal overlaps.
Such a description allows, for example, the inclusion of a thermal, incoherent background.

An imperfect beam recombination is modeled by a deviation $\epsilon$ of the pulse area from the ideal $\pi/2$ pulse. 
Following the treatment of an ideal three-level system without velocity selectivity~\cite{giese13}, the resulting state in the central exit port of the interferometer is given by 
 \begin{equation}
    \ket{\Psi_0}= \ii \cos \epsilon \frac{\ee^{\ii \varphi_{+2}}\ket{\psi_{+2}}+\ee^{\ii \varphi_{-2}}\ket{\psi_{-2}}}{\sqrt{2} } - \sin \epsilon \, \ee^{\ii \varphi_{0}}\ket{\psi_{0}}\text{.}
    \label{eq3}
\end{equation}
The relative population in the two outer exit ports is obtained from $\mathcal{P}_{\pm2} = 1 - \braket{\Psi_0|\Psi_0}$. 
Evaluating this expression yields the three-path fringe pattern
\begin{equation}
    \mathcal{P}_{\pm2} = B- A  \cos \Delta \phi - \eta \sin \bar \phi \cos( \Delta\phi/2)\text{,}
    \label{eq4}
\end{equation}
with the differential and mean phases defined as $\Delta \phi = \varphi_{+2}-\varphi_{-2}$ and $\bar \phi = (\varphi_{+2} - \varphi_{0}+\varphi_{-2}-\varphi_{0})/2$. 
Here, $B=(1+\sin^2\epsilon)(1-\mathbb{P}_{0})/2 + \mathbb{P}_0\cos^2\epsilon$ describes the shifted baseline, while $A= \mathcal{C}_0\cos^2\epsilon(1-\mathbb{P}_{0})/2$ quantifies the modified oscillation amplitude of the primary interference signal, which oscillates with $\Delta\phi$. 
Both quantities are affected by the imperfect beam splitter ($\mathbb{P}_0\neq0$) and recombination pulse ($\epsilon\neq0$), with the amplitude $A$ additionally depending on the intrinsic contrast $\mathcal{C}_0$.
This signal is further corrupted by the parasitic interference with the central path proportional to \mbox{$\eta=\eta_0\sqrt{\mathbb{P}_0(1-\mathbb{P}_{0})}\sin{2\epsilon}$}, which oscillates with $\Delta\phi/2$ and thus gives rise to a beating pattern.

The resulting modifications to $\mathcal{P}_{\pm2}$ from $\mathbb{P}_0\neq0$ via $\epsilon\neq0$ can mimic an interferometric signal when analyzed with the standard two-path model $\mathcal{P}_{\pm2}=B_0-A_0\cos(\Delta\phi_0)$.
In comparison to Eq.~\ref{eq4}, we find $B_0=(1+\sin^2\epsilon)/2$ and $A_0=C_0/2\cos^2\epsilon$ for $\mathbb{P}_0=0$.
For finite $\mathbb{P}_0\neq 0$, the baseline and oscillation amplitude are modified by $B=B_0+\delta B$ and $A=A_0+\delta A$, where
\begin{align}
    \delta A &= \mathcal{C}_0 \cos^2\epsilon (1-\mathbb{P}_0)/2\text{,}\\
    \delta B &= \mathbb{P}_0(1-3\sin^2\epsilon)/2\text{,}
\end{align}
and the contrast of the primary interference signal, $\mathcal{C}=A/B$, is modified accordingly. Additionally, a systematic phase shift $\Delta\phi=\Delta\phi_0 +\delta\phi$ arises, which, for example at mid-fringe ($\Delta\phi=\pi/2$), reads
\begin{equation}
\delta\phi=\frac{\pi}{2} - \arccos\left[\frac{\eta_0\sin\bar\phi}{\mathcal{C}_0}\sqrt{\frac{2\mathbb{P}_0}{1-\mathbb{P}_0}}2\tan\epsilon\right]\text{.}
\end{equation}

\subsection{Statistical analysis}\label{sec:47}

To analyze the measured population distributions, we model the corresponding probability density function (PDF) as a convolution of the baseline and interference contributions~\cite{derr26}. The baseline fluctuations are assumed to follow a Gaussian distribution $f_B(b)\sim \exp[- (b-\mu_B)^2/(2\sigma_B^2)]$, characterized by a standard deviation $\sigma_B$ and mean value $\mu_B$. The phase uncertainty due to these fluctuations at mid-fringe ($\Delta\phi=\pi/2$) is then given by $\sigma_{\Delta\phi}=\sigma_B/A$. We further consider inertial-sensitive operation in the presence of auxiliary and ambient vibrational noise with distinct distributions of the differential phase $f_{\Delta \phi}(\varphi)$. 
These distributions are defined over an interval of $4\pi$ to account for parasitic fringes of twice the period of the primary interference signal.
The corresponding distribution of the interference contribution, $f_A(a)$, associated with the last two terms in Eq.~\ref{eq4}, takes the general form
\begin{equation}
    f_A(a)= \sum\limits_i \frac{f_{\Delta \phi}(\varphi_i)}{|A\sin \varphi_i + \eta \sin \bar \phi  \sin(\varphi_i/2)/2|}\text{.}
\end{equation}
Here, $\varphi_i$ are solutions to $a = - A \cos \varphi_i - \eta \sin\bar\phi \cos (\varphi_i/2)$, which give rise to two solutions $\cos(\varphi_\pm/2)= \big[- \eta \sin \bar \phi \pm \sqrt{\eta^2 \sin^2 \bar \phi+ 8A (A-a)}\big]/(4A)$.

In the auxiliary noise environment, the phase scatter spans multiple fringe periods. 
We therefore assume a uniform distribution of the differential phase $\Delta\phi$.
The resulting contribution of the three-path fringe pattern is then given by
\begin{equation}
    f_A(a) = \frac{1}{\pi\sqrt{\eta^2 \sin^2 \bar \phi+ 8A (A-a)}} \left(\frac{1}{\sqrt{1-\cos^2(\varphi_+/2)}}+ \frac{1}{\sqrt{1-\cos^2(\varphi_-/2)}}\right)\text{,}
\end{equation}
which reduces to the established two-path result $f_A(a) =1/( \pi \sqrt{A^2-a^2})$ for $\eta=0$.

In the ambient noise environment, the phase scatter remains within a single fringe period.
We therefore assume a von Mises distribution $f_{\Delta \phi}(\varphi) = \exp[\kappa \cos(\varphi-\Delta \phi_0)]/[2 \pi I_0(\kappa)]$, where $\kappa$ is a concentration parameter characterizing the inverse width of phase fluctuations, $\Delta \phi_0$ the central phase to be estimated and $I_0$ the modified Bessel function.
For two-path fringe pattern with $\eta=0$, we find
\begin{equation}
    f_A(a)= \ee^{-\frac{\kappa \cos \Delta \phi_0 a}{A}}\frac{\cosh[\kappa \sqrt{1-a^2/A^2}\sin \Delta \phi_0]}{\pi I_0(\kappa)\sqrt{A^2-a^2}}\text{,}
\end{equation}
which in the limit of $\kappa\rightarrow 0$ reduces to the established result of a uniform phase distribution.

The PDF of the populations measured in the interferometer exit ports $\mathcal{P}_{\pm2}$ is given by the convolution $f_\mathcal{P}(p)= (f_B\ast f_A)(p)$. 
We fit the two- and three-path models to histograms of $300$ experimental shots using maximum-likelihood estimation and determine the statistical uncertainties by bootstrapping with $40$ resamples. When fitting the three-path model to the data without Raman purification, the parameters $A$, $\mu_B$, and $\sigma_B$ are fixed to values scaled from those obtained from the two-path fit to the data with purification. The resulting fit parameters are summarized in Table~\ref{tab3}.

\begin{table}[h]
\caption{
Fit results of the double Bragg interferometer without (DBD) and with Raman purification (DBD + DRD).
The oscillation amplitude $A$, baseline offset $\mu_B$, and technical noise width $\sigma_B$, as well as the central interferometer phase $\Delta\phi_0$ and concentration parameter $\kappa$, are obtained from fits of the probability density using the two-path model, assuming either a uniform or a von Mises phase distribution, respectively. The inertial phase noise width is characterized by $\kappa^{-1/2}$. The parasitic coupling strength $\eta\sin\bar\phi$ is extracted from fits to the DBD data, using a three-path model with a uniform phase distribution, where the parameters $A$, $\mu_B$, and $\sigma_B$ are fixed to values scaled from those obtained from the two-path fit to the DBD + DRD data.
}
\label{tab3}
\begin{tabular}{@{}lcccccc@{}}
\cmidrule(l){2-7}
& \multicolumn{3}{c}{\makecell{2-path model,\\ uniform phase}}
& \multicolumn{2}{c}{\makecell{2-path model,\\ von Mises phase}}
& \makecell{3-path model,\\ uniform phase} \\
\cmidrule(lr){2-4}
\cmidrule(lr){5-6}
\cmidrule(lr){7-7}
 & $A$ & $\mu_B$ & $\sigma_B$
& $\Delta\phi_0$ & $\kappa$ & $\eta\sin\bar\phi$ \\
\midrule
\textbf{DBD} & $0.311(5)$ & $0.565(5)$ & $0.051(3)$ & $\SI{0.61(3)}{\radian}$ & $6.0(4)$ & \multirow{2}{*}{$0.056(6)$} \\
\textbf{DBD + DRD} & $0.329(5)$ & $0.547(4)$ & $0.029(2)$ & $\SI{0.50(4)}{\radian}$ & $3.7(3)$ &  \\
\bottomrule
\end{tabular}
\end{table}

\pdfbookmark[0]{Data availability}{dataavailability}\noindent\textbf{Data availability.} The data used in this manuscript are available from the corresponding authors upon reasonable request.
\par\medskip

\pdfbookmark[0]{Code availability}{codeavailability}\noindent\textbf{Code availability.} The simulation code is available from the corresponding authors upon reasonable request.
\par\medskip

\pdfbookmark[0]{Acknowledgments}{acknowledgments}\noindent\textbf{Acknowledgments.}
We thank M. Gebbe for her contributions to the initial development of the experiment.
We are grateful to D. Derr and R. Li as well as to the QUANTUS team for fruitful and interesting discussions.
The authors also acknowledge contributions in the form of discussions from the Terrestrial Very-Long-Baseline Atom Interferometry (TVLBAI) proto-collaboration, as well as networking support from COST Actions CA23130 - Bridging high and low energies in search of quantum gravity (BridgeQG) and CA23115 - Relativistic Quantum Information (RQI).
This work is funded by the Deutsche Forschungsgemeinschaft (DFG, German Research Foundation) under Germany’s Excellence Strategy – EXC 2123/2 QuantumFrontiers – 390837967. We also acknowledge support from the QUEST-LFS, the German Space Agency (DLR) with funds provided by the Federal Ministry of Research, Technology and Space (BMFTR) due to an enactment of the German Bundestag under Grant Nos. DLR 50WM2450A, 50WM2450B, 50WM2450C and 50WM2450E (QUANTUS-VI), 50NA2601A (QTRAIN), and 50WM2563A (CARIOQA-GE II).
\par\medskip

\pdfbookmark[0]{Tools and resources}{toolsandresources}\noindent\textbf{Tools and resources.}
The authors used generative artificial-intelligence tools, namely Anthropic Claude (Fable 5.1 through the Claude Code interface) to cross-check the data analysis of the two-path and three-path models, and OpenAI ChatGPT (GPT-6 through the web interface) to copyedit the language.
All output was reviewed and verified by the authors, who take full responsibility for the entire content of this article.
\par\medskip

\pdfbookmark[0]{Author contribution}{authorcontribution}\noindent\textbf{Author contribution after CRediT scheme.} 
E.T.H \& S.K contributed equally to this work.
Conceptualization: E.T.H, S.K., E.G., Sv.Ab.;
Data curation: M.C., M.G., E.T.H.~(equal), S.K.~(equal);
Formal analysis: E.T.H., S.K.;
Funding acquisition: E.G., S.H., M.K., E.M.R., Sv.Ab.;
Investigation: M.C., M.G., E.T.H.~(equal), S.K.~(equal);
Methodology: E.G., S.K.;
Project administration: Sv.Ab.;
Resources: S.H., M.K., E.G., E.M.R.;
Supervision: S.H., Sv.Ab., M.K.;
Validation: M.G., S.H., M.K., E.M.R.;
Visualization: S.K.~(lead), E.T.H., E.G., Sv.Ab.;
Writing –- original draft: S.K.~(lead), E.T.H., E.G., Sv.Ab.;
Writing –- review \& editing: all authors.
\par\medskip

\pdfbookmark[0]{Additional information}{additionalinformation}\noindent\textbf{Additional information.}
The authors declare no competing financial interests.

\bibliography{bibliography}

\end{document}